\documentclass[preprint]{vgtc}

\usepackage{times}

\usepackage{mathptmx}

\onlineid{ws-AHIMR'26-10}

\preprinttext{Author's draft. Preprint version.}

\vgtccategory{Research}
\vgtcinsertpkg

\title{Heads-Up Agentic Interactions: Opportunities and Challenges}

\author{%
\parbox{1.05in}{\centering Shengdong Zhao\thanks{e-mail: zhao.shengdong@cityu.edu.hk}\\\scriptsize City University of Hong Kong}%
\and \parbox{1.05in}{\centering Hai-Ning Liang\thanks{e-mail: hainingliang@hkust-gz.edu.cn}\\\scriptsize The Hong Kong University of Science and Technology (Guangzhou)}%
\and \parbox{1.05in}{\centering Haiming Liu\thanks{e-mail: H.Liu@soton.ac.uk}\\\scriptsize University of Southampton}%
\and \parbox{1.05in}{\centering Nuwan Janaka\thanks{e-mail: nuwan.janaka@cityu.edu.hk}\\\scriptsize City University of Hong Kong}%
\and \parbox{1.05in}{\centering Ian Oakley\thanks{e-mail: ian.r.oakley@gmail.com}\\\scriptsize Korea Advanced Institute of Science and Technology (KAIST)}%
}

\abstract{%
Large language models are moving from question-answering systems toward agents that plan, call tools, and execute tasks over extended periods. Building on recent work that decomposes human-AI collaboration into specification, process, and evaluation alignment, we describe three recurring human actions in delegated work: specifying a goal, monitoring progress, and evaluating output. We refer to this pattern as the Specify-Monitor-Evaluate (S-M-E) cycle. When users coordinate multiple concurrent agents, the cycle creates an intermittent rhythm of attention, with high involvement at the beginning and end of a task and lighter monitoring during autonomous execution. The interaction problem is therefore not only how to control an agent, but how to support repeated specification, monitoring, and evaluation without drawing users away from ongoing physical activity. We argue that optical see-through smart glasses are a promising platform for this problem because they combine persistent availability with situated presentation in the physical world. We identify three research challenges for heads-up agentic interaction: low-friction specification, glanceable but information-rich monitoring, and precise correction.
}

\keywords{Heads-up computing; agentic AI; smart glasses; optical see-through head-mounted displays (OST-HMD); human-AI collaboration; attention management; wearable interaction.}

\hypersetup{
  pdftitle={Heads-Up Agentic Interactions: Opportunities and Challenges},
  pdfauthor={Shengdong Zhao, Hai-Ning Liang, Haiming Liu, Nuwan Janaka, and Ian Oakley},
  pdfkeywords={Heads-up computing; agentic AI; smart glasses; OST-HMD; human-AI collaboration; attention management; wearable interaction}
}

\usepackage{graphicx}
\usepackage{microtype}

\begin{document}

\firstsection{Introduction}
\maketitle

Over the past few years, AI tools have become part of ordinary research, writing, and programming practice. The shift matters for AR, MR, and wearable interaction because these tools increasingly ask users to coordinate work across time, context, and attention rather than to complete a single exchange on a screen.

The change has two parts. First, large language models now support work beyond routine assistance such as note-taking, formatting, and summarization. They increasingly handle tasks that require planning, synthesis, and review. Second, and more consequential for interaction design, the way users communicate with these systems has changed. In question-answering interaction, the user poses a question, the system returns an answer, and the exchange ends in a single turn. In agentic interaction, the user hands over a goal, and the system plans, decomposes, invokes tools, and executes over an extended period, consulting the user only at key checkpoints. The user's role shifts from asker to goal-setter and evaluator of outcomes. This shift from turn-based dialogue to delegated task execution has been observed in agent systems \cite{AutoGPT2023,Wu2023}, product releases \cite{Dohmke2024,OpenAITools2025}, and HCI research on interactive AI alignment \cite{Terry2023}.

These trends make a specific design question harder to avoid: what interaction paradigm supports delegated AI work when that work becomes routine rather than exceptional? This paper argues that optical see-through head-mounted displays (OST-HMDs) are a strong candidate platform and identifies the interaction problems that must be solved before that claim can become practical.

The article offers three main takeaways. First, it points to the Specify--Monitor--Evaluate cycle as a unit for analyzing delegated agent work. Second, it connects that cycle to heads-up computing and optical see-through smart glasses. Third, it highlights three interaction challenges for workshop discussion: low-friction specification, glanceable monitoring, and precise correction.

\section{From Asking to Delegating}

\subsection{A Changing Unit of Work}

Consider how the practice of a single skilled collaborator can change over a matter of months. Practitioner survey data show widespread adoption or planned adoption of AI tools in software development, while product releases have expanded from line-level autocomplete toward task-level workflows that include planning, building, testing, and reviewing code \cite{StackOverflow2024,Dohmke2024}. This trajectory is not universal. Many practitioners remain skeptical of AI-generated code, pointing to correctness, trust, and maintainability concerns \cite{StackOverflow2024}. Even so, people are increasingly using AI to code and to carry out other knowledge-work tasks, and the scope of what is delegated is expanding.

This restructuring yields, for any delegable task, a recurring cycle of three human actions. Recent work on interactive AI alignment formalizes these as specification (conveying goals and constraints), process alignment (monitoring and steering execution), and evaluation alignment (reviewing and correcting output) \cite{Terry2023}. We adopt this decomposition as the Specify-Monitor-Evaluate (S-M-E) cycle, the basic unit of human-agent collaboration for the remainder of this paper. The cycle generalizes across writing, coding, analysis, and design tasks, wherever a deliverable is handed off rather than produced entirely by hand.

The S-M-E cycle echoes earlier frameworks that also partitioned responsibility between human and automation, most notably mixed-initiative interaction \cite{Horvitz1999}, which describes systems that coordinate proactively between user and machine, and supervisory control \cite{Sheridan1992}, which models the human as a remote overseer of autonomous processes. What is new is not the decomposition itself, but the scale at which it now operates. The S-M-E pattern is becoming a commonplace work pattern rather than a specialized design case. When AI agents work autonomously over substantial intervals, interleaved S-M-E cycles can become a common structure of a knowledge worker's day. This timing pattern is front-loaded and back-loaded, with a lighter middle stretch during which the agent works autonomously and the user is free for other tasks. That timing pattern makes the S-M-E cycle a distinct design problem in the agentic context.

\subsection{An Intermittent Rhythm}

As noted above, the S-M-E cycle is front- and back-loaded: Specify and Evaluate demand close attention; the middle stretch does not. This opens up a new kind of attention gap that did not exist when the person was doing the work themselves. Work on OST-HMD reading while walking also treats attention switching as a first-order interface concern \cite{Bai2024}. Cognitive-task research has long documented the cost of rapid task switching \cite{Monsell2003}; the S-M-E cycle elevates this cost from an accident of scheduling to a central design variable.

\begin{figure}[t]
\centering
\includegraphics[width=\columnwidth]{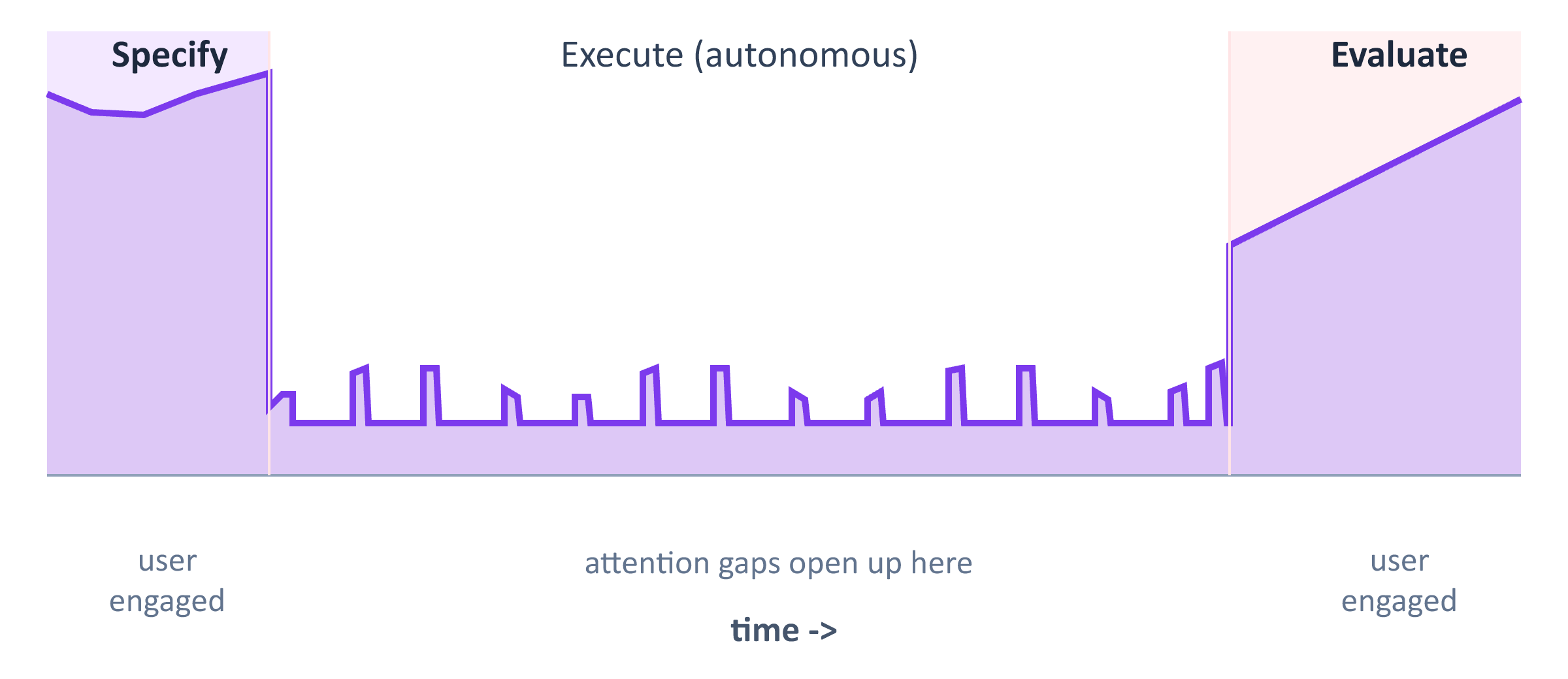}
\caption{The Specify-Monitor-Evaluate (S-M-E) cycle creates an intermittent rhythm. User attention is high during Specify and Evaluate, while autonomous execution contains short monitoring checks and attention gaps that can be used for other tasks.}
\label{fig:sme}
\end{figure}

We call this the intermittent rhythm of agentic work (Fig.~\ref{fig:sme}). Any interaction paradigm for delegated agent work has to account for this rhythm.

\section{From One Agent to Many}

If agentic collaboration frees up time in the middle of every task, the natural next step is to use that time for other tasks, each running through its own S-M-E cycle. Knowledge workers rarely have a single open thread. They typically juggle several projects with independent context, different states of progress, and problems of varying urgency. A single agent working alone would still leave much of this time idle. A team of agents, one per active thread, would not. Where the task structure allows it, knowledge workers may therefore come to work with a small team of concurrent agents rather than a single assistant.

A skeptic might point to the opposite industry trend: the most visible consumer products expose a single chat surface, and popular agentic frameworks such as LangGraph and OpenAI's Agents SDK emphasize orchestration behind a unified interface \cite{LangGraph2024,OpenAITools2025}. This does not rule out the multi-agent pattern. The single chat surface is a user interface choice. Behind it, many systems increasingly coordinate multiple agents or tools whose internal work is hidden from the user. AutoGPT, AutoGen, and OpenAI's deep research provide early examples of this shift \cite{AutoGPT2023,Wu2023,OpenAIDeepResearch2025}. As these systems mature, some of that multi-threaded coordination may become visible in the user-facing experience, especially for users who manage several open tasks.

Coordinating such a team does not reduce to adding more parallel throughput. Processing ten open threads strictly one after another wastes the gaps that motivated delegation in the first place, but human attention does not parallelize either. Rapid switching between demanding cognitive tasks carries a well-documented cost in both completion strategy and subjective stress \cite{Mark2008,Monsell2003}. The only workable strategy is interleaving: stepping away from Agent A during its execution gap to specify a new goal for Agent B, evaluate what Agent C has returned, or resolve a blocker for Agent D. Coordination becomes a dynamic, multi-threaded process paced by the gaps in each agent's S-M-E cycle rather than by the user's own schedule. This raises the design problem from interaction with a single agent to attention allocation across a team, a problem we return to in Section~\ref{sec:challenges}. Coordination itself is a substantial challenge: grouping related tasks, leaving intentional gaps for evaluation, and maintaining situational awareness across multiple open threads are all research questions in their own right.

This gives us a working premise: a basic form of future knowledge work may be one person plus a small team of agents, coordinated through some form of S-M-E cycling. The remaining question is what interaction paradigm can make this coordination efficient, low-effort, and sustainable.

\section{A Constraint Easy to Miss: Living a Life}

One possible answer is to treat the problem as a throughput optimization task: maximize productivity by having the user specify and evaluate continuously while agents run around the clock. That endpoint is undesirable. It turns delegated work into continuous supervision and leaves little room for exercise, travel, social life, or ordinary attention to the physical world. A useful agentic interface should let work continue without turning the user into an operations center for an agent workforce.

This changes the design target. The device we need is not one that anchors a person to a desk so they can supervise agents more continuously. It is one that lets the coordination of a person-agent team fit into daily life, capturing the value of delegated AI labor without requiring the user to give up the rhythm of the day to get it. Concretely, the interface should let users specify tasks wherever they happen to be, review results with minimal friction, and give precise corrective feedback without returning to a dedicated digital workspace each time.

\section{Why Smart Glasses}

Heads-up computing describes a vision in which computing is woven into the fabric of everyday life through body-compatible wearables, specifically a head-piece for information display and a hand-piece for interaction, designed to keep the user's attention on the physical world rather than on a device \cite{Zhao2023,Zhao2024}. The design goal is not to increase screen time but to reduce it, by surfacing information only when needed and in a form that does not displace the user from their current context. This vision gives us the framework for evaluating candidates.

\begin{figure}[t]
\centering
\includegraphics[width=\columnwidth]{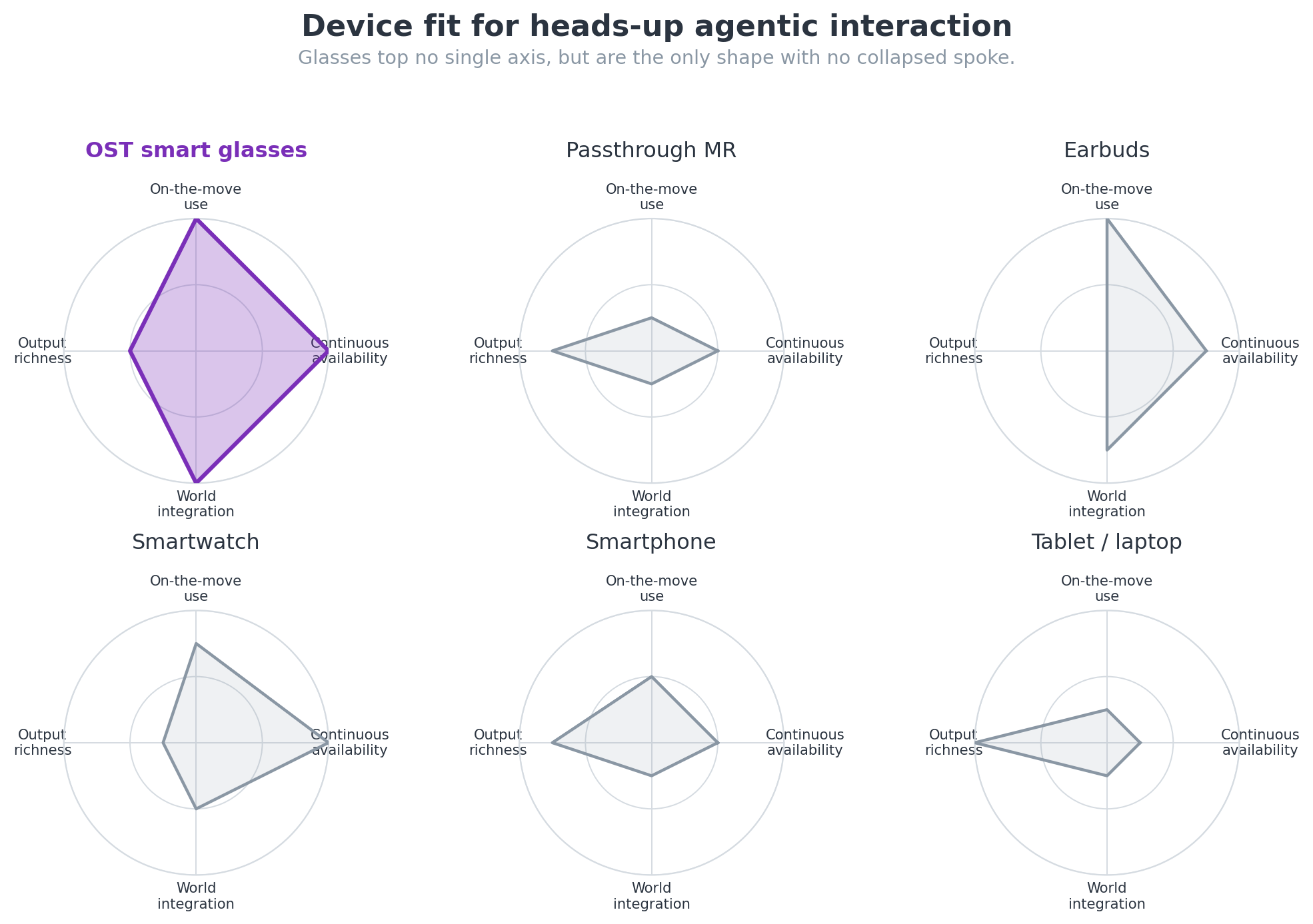}
\caption{Devices scored on four requirements of heads-up agentic knowledge work. No device leads on every axis, but every competitor falls to a low score on at least one requirement. OST smart glasses have the best potential when balancing all factors.}
\label{fig:devices}
\end{figure}

Given this constraint, which device comes closest to the ideal? Weighing the common candidates against one another, each falls short in a specific and instructive way. Phones are powerful, but structurally an attention sink: the moment the screen lights up, the visual field narrows to a few square inches and the physical world recedes. Earbuds free the hands and eyes, but the deliverables of knowledge work are predominantly visual; audio alone cannot support accurate evaluation of a report, a codebase, or a chart. Smartwatches have too little screen and too constrained an interaction vocabulary for anything beyond glanceable status. Tablets and laptops are, if anything, worse for this purpose: both require the user to sit down and stop (Fig.~\ref{fig:devices}).

Among these options, optical see-through head-mounted displays have the highest potential. OST-HMDs have two relevant properties. First, persistence of presence: OST smart glasses are the least obtrusive wearable form factor and are closest to the everyday experience of simply wearing glasses. They are therefore best positioned to use small fragments of otherwise-idle time, such as walking or waiting, that other devices cannot reach without being deliberately taken out. The device does not need to be brought out; it is already in the user's field of view, surfacing information only when needed. Video-passthrough MR headsets can also be worn continuously, but their weight, bulk, and camera-mediated view of the world make them closer to ``a computer you wear'' than to ``glasses you forget you have.''

Second, integration of digital and physical awareness: a well-designed pair of OST smart glasses can present information without occluding the wearer's perception of the physical world around them. Digital tasks can, in principle, be handled with minimal disruption to the user's engagement with their physical surroundings, not by switching between two worlds, but by attending to both within a single field of view. This combination of properties makes OST smart glasses a plausible habitat for embodied agents: an interaction platform embedded in the environment the user's body occupies, rather than one the user must step away from that environment to use. Systems such as VisionClaw \cite{Liu2026} have begun to demonstrate this potential, supporting early forms of agentic interaction directly within the glasses' field of view.

\section{Three Open Interaction Challenges}\label{sec:challenges}

Realizing this potential, however, requires solving three open interaction problems, one for each stage of the S-M-E cycle.

\subsection{Specify: Rich Intent Under Narrow Bandwidth}

How can a user convey a complex request quickly and precisely through a device with limited input bandwidth? Speech is a natural starting point but is less usable in public or noisy settings. Gaze, subtle gesture, and even EMG-based signals are candidate complementary channels. Prior work on conversation-friendly subtle menus \cite{Cai2023}, multimodal gaze--gesture--speech interaction in AR \cite{Wang2021}, and grounding free-form gestures through LLM agents \cite{Zeng2024} points toward richer input vocabularies. Beyond input mechanics, specification is also an information-need elicitation problem: search-behaviour models can help infer the task behind sparse requests \cite{Zhang2025}, while empirical work shows that users naturally combine modalities when requesting situated information \cite{Wang2024}. DIMIRA-HUC frames this as a broader agenda for interactive multimodal retrieval and access in heads-up computing \cite{Liu2025}. What is missing is a combined, context-adaptive input strategy that conveys intent with both precision and social grace, without requiring an interaction that draws attention to itself.

\subsection{Monitor: High Information Density, Low Cognitive Load}

How can a user comprehensively and comprehensibly review complex agent output through a narrow field of view? Agent output may take the form of a written report, a block of code, or a data visualization; the display area available on current smart glasses is small by comparison. Presenting sufficient information density without imposing excessive cognitive load is a substantial open design problem, closely related to prior work on attention-maintaining secondary information presentation on OST-HMDs \cite{Janaka2022}, in-context AI-assisted review during daily activity \cite{Cai2024}, and in-the-wild glanceable AR \cite{Lu2023}. The problem is therefore not simply compression, but adaptive information access: adaptive agents must manage attentional demands while deciding what to surface and when \cite{Syiem2024}.

\subsection{Evaluate: Precise, Low-Cost Correction}

How can a user give an agent precise, effective corrective feedback when its output falls short? This requires an intuitive way to point at a problem, delimit its scope, and supply additional context. The challenge is not only technical input design; it also concerns how correction is represented in the interaction. A pattern reminiscent of the Jevons paradox in economics \cite{Alcott2005} is useful here: greater agent autonomy does not eliminate verification cost, but relocates it. As agents take on more, the cost of checking their work moves to the evaluation stage. If left unaddressed, this cost can consume the time delegation was meant to free. Verification-cost reduction should therefore be treated as a first-class design goal, not an afterthought to output quality.

All three challenges converge on a single underlying requirement: the ability to accomplish Specify, Monitor, and Evaluate without interrupting the user's current activity or requiring them to fully redirect their attention away from it. Collaboration has to fit the user's current situation and posture rather than displacing it. We use the term heads-up agentic interaction for this requirement: interaction that fits the moment and the situation the body is already in.

\section{Toward a Research Agenda}

The three challenges above are not speculative; early systems from our own and related work already touch each of them, even though none was designed with heads-up agentic interaction explicitly in mind. On the specify side, proactive, gaze- and context-driven triggering of AI assistance on smart glasses \cite{Cai2025} points toward richer, situation-aware input. A complementary, non-wearable strategy appears in general-purpose agent harnesses such as OpenHuman \cite{OpenHuman2026}, which continuously ingest a user's accounts and activity into persistent memory so that much of a request's context need not be specified at all. On the monitor side, glanceable AR \cite{Lu2021} begins to address how information can be surfaced without displacing the user's primary task. On the evaluate side, wearable email assistance on smart glasses \cite{Zhou2024} starts to tackle the challenge of letting users quickly review and correct agent outputs. Supporting persistent multi-agent coordination will require these currently separate strands of input, presentation, correction, and infrastructure research to converge.

None of this constitutes a unified account of how Specify, Monitor, and Evaluate should be orchestrated across several concurrent agents rather than one. This gap is a strong fit for an ISMAR workshop: it brings together AR/MR interaction researchers, AI systems researchers, and HCI practitioners around the concrete problem of heads-up agentic interaction before agentic AI interaction settles into patterns inherited from earlier devices.

\section{Conclusion}

This paper argues that the shift from question-answering to agentic AI collaboration restructures knowledge work into an intermittent Specify-Monitor-Evaluate cycle; that scaling this to multiple concurrent agents raises attention allocation, not raw throughput, as the binding constraint; that a useful response to this constraint requires a device that fits agent collaboration into daily life rather than displacing it; and that optical see-through smart glasses are the strongest candidate for this role. Realizing that promise requires solving three concrete interaction challenges: rich, low-friction specification; high-density, low-load monitoring; and precise, low-cost evaluation. Each is a substantial research problem for the AR/MR community. Heads-up agentic interaction therefore deserves attention as a workshop topic now, while the interaction paradigm around agentic AI is still unsettled.

\acknowledgments{This work was partially supported by the Start-up Grant from City University of Hong Kong (Project No. 9610677).}

\bibliographystyle{abbrv-doi}
\bibliography{references}

@article{Alcott2005,
  author = {B. Alcott},
  title = {Jevons' Paradox},
  journal = {Ecological Economics},
  year = {2005},
  volume = {54},
  number = {1},
  pages = {9--21}
}

@inproceedings{Bai2024,
  author = {Y. Bai and A. Ikkala and A. Oulasvirta and S. Zhao and L. J. Wang and P. Yang and P. Xu},
  title = {Heads-Up Multitasker: Simulating Attention Switching on Optical Head-Mounted Displays},
  booktitle = {Proc.\ CHI},
  series = {CHI '24},
  year = {2024},
  pages = {1--18},
  doi = {10.1145/3613904.3642540},
  publisher = {ACM},
  address = {New York, NY, USA}
}

@inproceedings{Cai2024,
  author = {R. Cai and N. Janaka and Y. Chen and L. Wang and S. Zhao and C. Liu},
  title = {{PANDALens}: Towards {AI}-Assisted In-Context Writing on {OHMD} During Travels},
  booktitle = {Proc.\ CHI},
  series = {CHI '24},
  year = {2024},
  doi = {10.1145/3613904.3642320},
  publisher = {ACM},
  address = {New York, NY, USA}
}

@inproceedings{Cai2025,
  author = {R. Cai and N. Janaka and H. Kim and Y. Chen and S. Zhao and Y. Huang and D. Hsu},
  title = {{AiGet}: Transforming Everyday Moments into Hidden Knowledge Discovery with {AI} Assistance on Smart Glasses},
  booktitle = {Proc.\ CHI},
  series = {CHI '25},
  year = {2025},
  doi = {10.1145/3706598.3713953},
  publisher = {ACM},
  address = {New York, NY, USA}
}

@inproceedings{Cai2023,
  author = {R. Cai and N. N. P. K. Janaka and S. Zhao and M. Sun},
  title = {{ParaGlassMenu}: Towards Social-Friendly Subtle Interactions in Conversations},
  booktitle = {Proc.\ CHI},
  series = {CHI '23},
  year = {2023},
  pages = {1--21},
  doi = {10.1145/3544548.3581065},
  publisher = {ACM},
  address = {New York, NY, USA}
}

@misc{Dohmke2024,
  author = {T. Dohmke},
  title = {{GitHub Copilot Workspace}: Welcome to the Copilot-Native Developer Environment},
  year = {2024},
  month = apr,
  url = {https://github.blog/news-insights/product-news/github-copilot-workspace/},
  note = {Accessed July 5, 2026}
}

@inproceedings{Horvitz1999,
  author = {E. Horvitz},
  title = {Principles of Mixed-Initiative User Interfaces},
  booktitle = {Proc.\ CHI},
  series = {CHI '99},
  year = {1999},
  pages = {159--166},
  doi = {10.1145/302979.303030},
  publisher = {ACM},
  address = {New York, NY, USA}
}

@inproceedings{Janaka2022,
  author = {N. Janaka and C. Haigh and H. Kim and S. Zhang and S. Zhao},
  title = {Paracentral and Near-Peripheral Visualizations: Towards Attention-Maintaining Secondary Information Presentation on {OHMDs} During In-Person Social Interactions},
  booktitle = {Proc.\ CHI},
  series = {CHI '22},
  year = {2022},
  doi = {10.1145/3491102.3502127},
  publisher = {ACM},
  address = {New York, NY, USA}
}

@misc{LangGraph2024,
  author = {{LangChain Team}},
  title = {{LangGraph}: Multi-Agent Workflows},
  year = {2024},
  month = jan,
  url = {https://www.langchain.com/blog/langgraph-multi-agent-workflows},
  note = {Accessed July 5, 2026}
}

@inproceedings{Liu2025,
  author = {H. Liu and S. Zhao and S. Wang and P. Hansen and I. Oakley and K.-D. Le},
  title = {Designing Interactive Multimodal Information Retrieval and Access for Heads Up Computing ({DIMIRA-HUC})},
  booktitle = {Proc.\ CHIIR},
  series = {CHIIR '25},
  year = {2025},
  pages = {416--418},
  doi = {10.1145/3698204.3716482},
  publisher = {ACM},
  address = {New York, NY, USA}
}

@article{Liu2026,
  author = {X. Liu and D. Lee and E. J. Gonzalez and M. Gonzalez-Franco and R. Suzuki},
  title = {{VisionClaw}: Always-On {AI} Agents Through Smart Glasses},
  journal = {arXiv preprint arXiv:2604.03486},
  year = {2026}
}

@inproceedings{Lu2021,
  author = {F. Lu and D. A. Bowman},
  title = {Evaluating the Potential of Glanceable {AR} Interfaces for Authentic Everyday Uses},
  booktitle = {Proc.\ IEEE VR},
  series = {VR '21},
  year = {2021},
  pages = {768--777},
  doi = {10.1109/VR50410.2021.00104},
  publisher = {IEEE},
  address = {Piscataway, NJ, USA}
}

@inproceedings{Lu2023,
  author = {F. Lu and L. Pavanatto and D. A. Bowman},
  title = {In-the-Wild Experiences with an Interactive Glanceable {AR} System for Everyday Use},
  booktitle = {Proc.\ SUI},
  series = {SUI '23},
  year = {2023},
  doi = {10.1145/3607822.3614515},
  publisher = {ACM},
  address = {New York, NY, USA}
}

@inproceedings{Mark2008,
  author = {G. Mark and D. Gudith and U. Klocke},
  title = {The Cost of Interrupted Work: More Speed and Stress},
  booktitle = {Proc.\ CHI},
  series = {CHI '08},
  year = {2008},
  pages = {107--110},
  doi = {10.1145/1357054.1357072},
  publisher = {ACM},
  address = {New York, NY, USA}
}

@article{Monsell2003,
  author = {S. Monsell},
  title = {Task Switching},
  journal = {Trends in Cognitive Sciences},
  year = {2003},
  volume = {7},
  number = {3},
  pages = {134--140},
  doi = {10.1016/S1364-6613(03)00028-7}
}

@misc{OpenAIDeepResearch2025,
  author = {{OpenAI}},
  title = {Introducing Deep Research},
  year = {2025},
  month = feb,
  url = {https://openai.com/index/introducing-deep-research/},
  note = {Accessed July 5, 2026}
}

@misc{OpenAITools2025,
  author = {{OpenAI}},
  title = {New Tools for Building Agents},
  year = {2025},
  month = mar,
  url = {https://openai.com/index/new-tools-for-building-agents/},
  note = {Accessed July 5, 2026}
}

@article{Syiem2024,
  author = {B. Syiem and R. M. Kelly and T. Dingler and J. Goncalves and E. Velloso},
  title = {Addressing Attentional Issues in Augmented Reality with Adaptive Agents: Possibilities and Challenges},
  journal = {International Journal of Human-Computer Studies},
  year = {2024},
  volume = {190},
  pages = {103324},
  doi = {10.1016/j.ijhcs.2024.103324}
}

@article{Wang2021,
  author = {Z. Wang and H. Wang and H. Yu and F. Lu},
  title = {Interaction with Gaze, Gesture, and Speech in a Flexibly Configurable Augmented Reality System},
  journal = {IEEE Transactions on Human-Machine Systems},
  year = {2021},
  volume = {51},
  number = {5},
  pages = {524--534},
  doi = {10.1109/THMS.2021.3097973}
}

@book{Sheridan1992,
  author = {T. B. Sheridan},
  title = {Telerobotics, Automation, and Human Supervisory Control},
  publisher = {MIT Press},
  address = {Cambridge, MA, USA},
  year = {1992}
}

@misc{AutoGPT2023,
  author = {{Significant Gravitas}},
  title = {{AutoGPT}: Build, Deploy, and Run {AI} Agents},
  year = {2023},
  url = {https://github.com/Significant-Gravitas/AutoGPT},
  note = {GitHub repository; accessed July 5, 2026}
}

@misc{StackOverflow2024,
  author = {{Stack Overflow}},
  title = {2024 Developer Survey: {AI}},
  year = {2024},
  url = {https://survey.stackoverflow.co/2024/ai},
  note = {Accessed July 5, 2026}
}

@article{Terry2023,
  author = {M. Terry and C. Kulkarni and M. Wattenberg and L. Dixon and M. R. Morris},
  title = {Interactive {AI} Alignment: Specification, Process, and Evaluation Alignment},
  journal = {arXiv preprint arXiv:2311.00710},
  year = {2023},
  doi = {10.48550/arXiv.2311.00710}
}

@misc{OpenHuman2026,
  author = {{tinyhumans.ai}},
  title = {{OpenHuman}: An Open-Source Agentic Assistant with Persistent Memory},
  year = {2026},
  url = {https://github.com/tinyhumansai/openhuman},
  note = {GitHub repository, v0.54.0; accessed July 6, 2026}
}

@inproceedings{Wang2024,
  author = {S. Wang and H. Kim and N. Janaka and K. Yue and H.-L. Nguyen and S. Zhao and H. Liu and K.-D. Le},
  title = {{``What's This?''}: Understanding User Interaction Behaviour with Multimodal Input Information Retrieval System},
  booktitle = {Proc.\ MobileHCI Adjunct},
  series = {MobileHCI '24 Adjunct},
  year = {2024},
  articleno = {3},
  pages = {1--7},
  doi = {10.1145/3640471.3680230},
  publisher = {ACM},
  address = {New York, NY, USA}
}

@article{Wu2023,
  author = {Q. Wu and G. Bansal and J. Zhang and Y. Wu and B. Li and E. Zhu and L. Jiang and X. Zhang and S. Zhang and J. Liu and A. H. Awadallah and R. W. White and D. Burger and C. Wang},
  title = {{AutoGen}: Enabling Next-Gen {LLM} Applications via Multi-Agent Conversation},
  journal = {arXiv preprint arXiv:2308.08155},
  year = {2023},
  doi = {10.48550/arXiv.2308.08155}
}

@article{Zeng2024,
  author = {X. Zeng and X. Wang and T. Zhang and C. Yu and S. Zhao and Y. Chen},
  title = {{GestureGPT}: Toward Zero-Shot Free-Form Hand Gesture Understanding with Large Language Model Agents},
  journal = {Proceedings of the ACM on Human-Computer Interaction},
  year = {2024},
  volume = {8},
  number = {ISS},
  pages = {462--499},
  doi = {10.1145/3698145}
}

@inproceedings{Zhang2025,
  author = {J. Zhang and H. Liu},
  title = {Theory-Based User Search Behaviour Modelling and Understanding through Search Log Analysis},
  booktitle = {Proc.\ CHIIR},
  series = {CHIIR '25},
  year = {2025},
  pages = {298--309},
  doi = {10.1145/3698204.3716462},
  publisher = {ACM},
  address = {New York, NY, USA}
}

@inproceedings{Zhao2024,
  author = {S. Zhao and I. Oakley and Y. Huang and H. Liu and C. Liu},
  title = {Heads-Up Computing: Opportunities and Challenges of the Next Interaction Paradigm with Wearable Intelligent Assistants},
  booktitle = {Proc.\ UbiComp Companion},
  series = {UbiComp Companion '24},
  year = {2024},
  pages = {960--963},
  doi = {10.1145/3675094.3677563},
  publisher = {ACM},
  address = {New York, NY, USA}
}

@article{Zhao2023,
  author = {S. Zhao and F. Tan and K. Fennedy},
  title = {Heads-Up Computing: Moving Beyond the Device-Centered Paradigm},
  journal = {Communications of the ACM},
  year = {2023},
  volume = {66},
  number = {9},
  pages = {56--63},
  doi = {10.1145/3571722}
}

@inproceedings{Zhou2024,
  author = {C. Zhou and Z. Yan and A. Ram and Y. Gu and Y. Xiang and C. Liu and Y. Huang and W. T. Ooi and S. Zhao},
  title = {{GlassMail}: Towards Personalised Wearable Assistant for On-the-Go Email Creation on Smart Glasses},
  booktitle = {Proc.\ DIS},
  series = {DIS '24},
  year = {2024},
  pages = {372--390},
  doi = {10.1145/3643834.3660683},
  publisher = {ACM},
  address = {New York, NY, USA}
}

\end{document}